\documentclass[runningheads]{llncs}
\usepackage[T1]{fontenc}
\usepackage{graphicx}
\usepackage[inline]{enumitem}
\usepackage{graphicx}
\usepackage{tikz}
\usepackage{siunitx}
\usepackage{quoting}
\quotingsetup{leftmargin=14pt, rightmargin=14pt}
\usepackage{xcolor} 
\usepackage{booktabs}
\usepackage{bbm}
\usepackage{csvsimple}
\usepackage{pgf-pie}

\newcommand{\ie}{\emph{i.e.}}
\newcommand{\eg}{\emph{e.g.}}
\newcommand{\Eg}{\emph{E.g.}}
\newcommand{\wrt}{\emph{w.r.t. }}

\newcommand{\vs}{\emph{vs. }}
\newcommand{\code}[1]{{$\langle$C-{\romannumeral #1}$\rangle$}}
\newcommand{\para}[1]{\bigskip\noindent{\textbf{\textit{#1. }}}}

\begin{document}

\title{What is ``Good'' for IR-for-Good?\\A Critical Analysis of the Values and Norms in Societally-Motivated IR Research}
\titlerunning{What is ``Good'' for IR-for-Good?}
%

\iftrue
\author{
Bhaskar Mitra\inst{1}\orcidID{0000-0002-5270-5550}
\and
Maria Heuss\inst{2}\orcidID{0000-0001-5360-9627}
}
\authorrunning{B. Mitra and M. Heuss}
\institute{
Independent Researcher, Tiohtià:ke / Mooniyang / Montréal, Canada\\
\email{bhaskar.mitra@acm.org}
\and
University of Amsterdam, Amsterdam, The Netherlands\\
\email{m.c.heuss@uva.nl}
}
\fi

\maketitle
\setcounter{footnote}{0} 

\begin{abstract}
Information retrieval (IR) research is shaped by the normative values, political ideologies, and sociotechnical imaginaries of its research community.
In this work, we systemically analyze the accepted papers at the ECIR 2026 IR-for-Good Track to elicit and understand what the IR-for-Good community values and relevant community norms.
Our analysis reveal that the IR-for-Good community value a large set of desirable system behaviours and social outcomes.
However, we also find that this work is largely depoliticized and conducted through technocentric lenses by researchers who are most commonly affiliated with well-funded institutions in the Global North.

\end{abstract}

\noindent
{\small
\textbf{\textit{Generative AI usage statement. }}
We hereby declare that no generative AI technologies were used in our data analysis nor in the writing of this paper.
Any use of em-dashes in the text are joyful defiant acts of human expression reclaiming back what the machine tries to steal from us.
}
\section{Introduction}
\label{sec:intro}
\begin{quoting}
    ``\textit{In controversies about technology and society, there is no idea more provocative than the notion that technical things have political qualities.}''
    \begin{flushright}
    -- Langdon Winner, \textit{Do Artifacts Have Politics?} (1980)
    \end{flushright}
\end{quoting}
Information retrieval (IR) applications---such as search engines, chatbots, and recommender systems---are sociotechnical systems with embedded politics~\cite{introna2000shaping} that have been shown to shape public opinion~\cite{epstein2015search} and perpetuate historical prejudices and discriminatory perspectives~\cite{noble2018algorithms,graham2023investigating}.
Consequently, there have been several calls~\cite{belkin1976some,culpepper2018research,olteanu2021facts,trippas2025report} within the field to ensure that IR prioritizes concerns of societal import leading to the emergence of new conferences (\eg, SEASON\footnote{\url{https://searchenginesandsociety.net/}}), conference tracks (\eg, ECIR IR-for-Good,\footnote{\url{https://ecir2026.eu/calls/call-for-ir-for-good-papers}} Web Conference Responsible Web,\footnote{\url{https://www2026.thewebconf.org/calls/research-tracks.html}} and Web Conference Web4Good\footnote{\url{https://www2026.thewebconf.org/calls/web4good.html}}), and workshops (\eg, FAccTRec\footnote{\url{https://facctrec.github.io/}} and JEDI\footnote{\url{https://jedi.inertial.science/}}) to encourage more societally-motivated IR research.
However, what constitutes ``societal good'' is itself a contested topic that must be negotiated within the community whose members embody diverse values, cultures, politics, identities, privileges, lived experiences, and readings of history.
A prerequisite for such negotiations is that we make explicit the underlying normative values~\cite{vrijenhoek2023report}, frames~\cite{mitra2026towards}, and sociotechnical imaginaries~\cite{mitra2025search} that saliently shape IR research.

We, the authors of this paper, served as the ECIR 2026 IR-for-Good Track Chairs.
In the 2026 edition of the track, we foregrounded the need for the IR community to critically deliberate on what societal good it aims to accomplish by adopting ``What is IR-for-Good?'' as its official theme for the track and encouraged authors to make explicit their theories of change~\cite{anand2026report,mitra2025ir}.
Following from that initiative, in this work we systemically analyze the accepted papers from the 2026 edition of the track to elicit and understand what the community values.
Our analysis is not value-neutral.
We reject the notion that scientific analysis can be performed from a ``neutral'' viewpoint---what Haraway~\cite{haraway2013situated} calls ``\textit{the God trick of seeing everything from nowhere}''---and explicitly adopt a critical lens~\cite{mitra2026towards} in our analysis.
By analyzing the values of the IR-for-Good community, as reflected in the 2026 edition of the track, we visibilize and challenge some of the implicit norms within the field to promote a culture of critical reflexivity.

Our analyses reveal that the IR-for-Good community value a large set of desirable system behaviours and social outcomes.
However, we find that this work is largely depoliticized and conducted through technocentric lenses by researchers who are mostly affiliated with well-funded institutions in the Global North.
\section{Related Work}
\label{sec:related}
It is well-established in many scholarly disciplines like science and technology studies (STS), philosophy of science, critical theory (CT), digital humanism, and human-computer interaction (HCI) that the pursuits of scientific knowledge and technology development are saliently value-laden, and that these values are subsequently encoded in the downstream artifacts produced by these endeavours~\cite{winner2017artifacts,nissenbaum2001computer}.
The Vienna manifesto on Digital humanism~\cite{werthner2020vienna} states:
\begin{quoting}
    ``\textit{Like all technologies, digital technologies do not emerge from nowhere.
    They are shaped by implicit and explicit choices and thus incorporate a set of values, norms, economic interests, and assumptions about how the world around us is or should be.
    Many of these choices remain hidden in software programs implementing algorithms that remain invisible.}''
\end{quoting}
In HCI, approaches like value-sensitive design~\cite{friedman1996value} and speculative design~\cite{auger2013speculative} foreground the role of values in the design process.
In other areas of computing, critical scholarship expose and challenge the values embedded in research.
Examples include Rogaway's essay~\cite{rogaway2015moral} on the politics of cryptography and the critical study of the values encoded in machine learning (ML) research by Birhane et al.~\cite{birhane2022values}.
The latter is the closest to---and heavily influenced---our current work.

Likewise, the design of IR systems have encoded political values.
Introna and Nissenbaum~\cite{introna2000shaping} clarify that how search engines make some websites prominent while rendering others systemically invisible is a political act.
Noble~\cite{noble2018algorithms} demonstrates how Google's search results systemically reinforces racism and misogyny.
Graham~\cite{graham2023investigating,graham2023ethical} illustrates how Google's autocomplete feature promotes sexist and queerphobic stereotypes, while Urman et al.~\cite{urman2022auditing} report how search engines reproduce ethnic and gender biases about migrant populations.
These problems are not unique to Google.
Thompson~\cite{thompson2022fed} report how Bing and DuckDuckGo surface content more supportive of right-wing conspiracy theories compared to Google.
The ability of search engines to manipulate public opinion and electoral outcomes~\cite{epstein2015search}, further intensified by emerging risks of AI persuasion~\cite{mitra2024sociotechnical,mitra2025emancipatory}, make them attractive targets for ideological imposition by right-wing movements~\cite{sundin2026undesirable} and authoritarian state~\cite{noble2025president,lu2025we} and individual~\cite{kerr2025musk,taylor2025musk} actors.
It is in this political context that the IR community should critically interrogate the dominance of corporate influence over IR's sociotechnical imaginaries~\cite{mitra2025search} and the prevalence of (neo)liberal frames in IR research~\cite{mitra2026towards}.
We situate our work in response to recent calls to interrogate normative values in IR, \eg, by the NORMalize workshops~\cite{vrijenhoek2023report} and CHIIR 2027 conference\footnote{\url{https://chiir2027.github.io/values-in-focus.html}}.
We refuse to be neutral on issues of structural oppression and echo the demands of the SWIRL 2025~\cite[Section 7]{trippas2025report} and JEDI~\cite{mitra2026jedi} workshops to center concerns of social justice, emancipation, and democracy in IR.

\section{Methodology}
\label{sec:method}
We analyze 19 papers that were published at the ECIR 2026 IR-for-Good Track.
These papers are available in the conference proceedings\footnote{\url{https://link.springer.com/book/10.1007/978-3-032-21324-2?page=2\#toc}} published by Springer.

To qualitatively analyze these papers with respect to their stated and implicit values, perspectives, politics, and engagement with societal concerns, both authors of this paper independently read the full text of each paper and carefully annotated relevant contiguous spans of text---that range from individual words up to a few sentences---according to the 8-category coding scheme listed below.
\begin{enumerate}[label=$\langle$C-\roman*$\rangle$]
    \item \textbf{Desirable attribute or outcome}:
    This code is assigned to texts describing desirable attributes of the system (\eg, fairness) or retrieved information (\eg, verifiability), or desirable social outcomes (\eg, emancipation).
    \item \textbf{Undesirable attribute or outcome}:
    This is assigned to mentions of undesirable attributes of the system (\eg, compute cost) or retrieved information (\eg, hallucinations), or undesirable social outcomes (\eg, misinformation).
    \item \textbf{Claim, position, or assumption of social importance}:
    This is assigned to stated claims,  positions, or assumptions relevant to our analysis.
    \item \textbf{Political ideologies or concepts}:
    This is assigned to texts describing (or relevant to) sociopolitical ideologies or frames in the paper.
    \item \textbf{Mitigation strategy}:
    This is assigned to texts describing mitigation strategies or solutions proposed in the paper.
    \item \textbf{Methodological / operational assumptions and constructs}:
    This is assigned to assumptions and operational constructs mentioned in the paper.
    \item \textbf{Limitations or potential negative externalities of current work}:
    This is assigned to limitations and potential negative externalities of the approach proposed in the paper.
    \item \textbf{Tensions or conflicts}:
    This is assigned to mentions of inherent tensions between different goals or outcomes of IR research.
\end{enumerate}
We annotated relevant texts directly in the PDF file of the conference proceedings using a Chrome browser extension called Tractor Beam\footnote{\url{https://chromewebstore.google.com/detail/kgmfffbnpceacpnakldldoijephhcngn}}.
Tractor Beam allows the text annotations to be overlapping---\ie, the same phrase can be part of multiple annotations.
The browser extension, in addition to visually displaying the annotations in the PDF file, also allows all annotations to be exported out of the tool in JSON format.
The two authors of this paper independently annotated a total of 708 and 561 text spans, respectively.
Table~\ref{tbl:coding-stats} shows the counts of text spans broken down by the different codes for each annotator.
Post annotation, we focused on the union of the two sets of text spans rather than the differences between the sets because for the planned analysis it was more important to recall as many interesting text spans as possible.

\begin{table}[t]
    \begin{center}
        \caption{Number of text spans we annotated for each category code and in total.}
        \label{tbl:coding-stats}
        \begin{tabular}{lcccccccc|c}
        \textbf{Annotator} & \textbf{\code{1}} & \textbf{\code{2}} &  \textbf{\code{3}} & \textbf{\code{4}} & \textbf{\code{5}} & \textbf{\code{6}} & \textbf{\code{7}} & \textbf{\code{8}} & \textbf{Total}\\\hline
        First author & 142 & 42 & 335 & 22 & 41 & 55 & 52 & 19 & 708 \\
        Second author & 140 & 75 & 199 & 43 & 21 & 25 & 48 & 10 & 561 \\\hline
        \end{tabular}
	\end{center}
    \vspace{-1em}
\end{table}

After the initial round of annotating the text, each author independently went through all the annotations---via both the extracted dataset file and using the browser plug-in that shows the annotated text spans in the context of the source paper---and tried to identify common patterns across papers.
Then both authors met to discuss their individual findings and converge to a single set of themes for analysis that we present in Section~\ref{sec:analysis}.
Finally, we qualitatively analyzed the papers in the context of each identified themes, considering both annotated text spans and the full text of the papers, as appropriate.

We note upfront that the focus of our analysis is structural, and our goal is not to critique any individual work.
When citing specific examples, we refrain from using direct identifiers for papers or using exact quotes from them.
We acknowledge that this does not fully conceal the identity of the papers.
We strongly discourage the reader from trying to ascertain their identities.
\section{Analysis and Findings}
\label{sec:analysis}
Our analysis of ECIR 2026 IR-for-Good Track papers provides several interesting insights into the values and norms of the community that we discuss next.

\subsection{What do authors value?}

\begin{figure}[t]
    \centering
    \includegraphics[width=\linewidth]{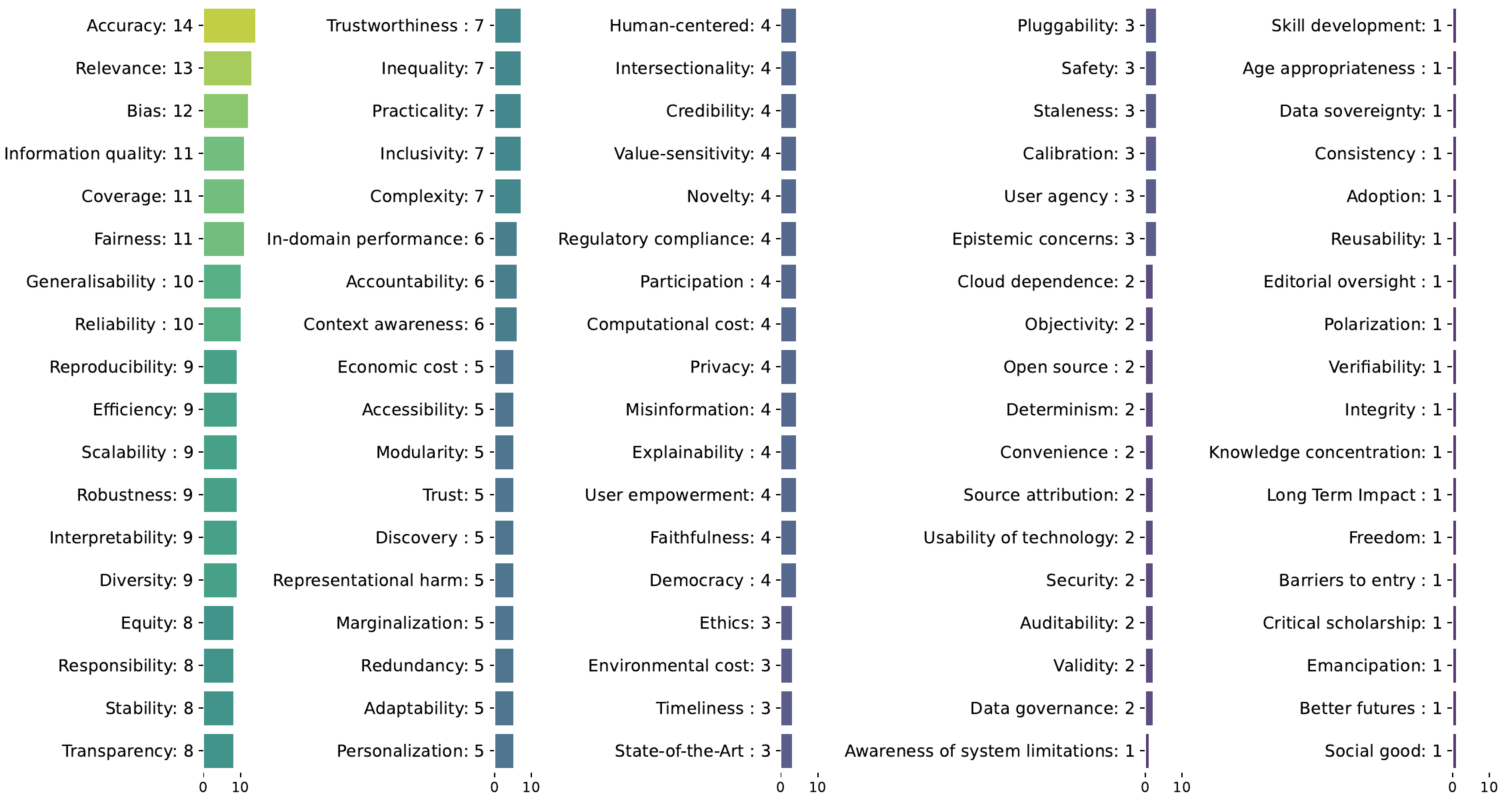}
    \caption{List of values we found in the corpus, with count of mentioning papers.}
    \label{fig:wordcloud}
\end{figure}

We use the same conceptualization of the term ``value'' here as Birhane et al.~\cite{birhane2022values}.
This conceptualization adapted to our context focuses on what attributes of a system or retrieved information or what societal outcome is considered desirable (\ie, valued).
We also include undesirable attributes, where authors value the absence thereof, in our analysis.
For our analysis, we merge values that we consider sufficiently close (\eg, ``\textit{decomposability}'' and  ``\textit{modularity}'')  and count the distinct papers that mention them.
This yield a set of 90 distinct values.
To ensure we cover all mentions of these values, we explicitly search each paper for each value, counting only one occurrence of each value per paper.
We only consider when the term signifies what the authors value with respect to the system, system output, research methodology, and societal outcome, not unrelated usages of the terms.
Overall, the most frequently mentioned values are accuracy (14 papers), relevance (13), bias (12), information quality (11), coverage (11), fairness (11), generalizability (10) and reliability (10).
Note that we do not measure how often values get mentioned in each paper nor how much significance authors associate with them.
Figure~\ref{fig:wordcloud} shows a summary of the identified values. 

Values relevant to ``\textit{FACTS-IR}''~\cite{olteanu2021facts} such as ``\textit{fairness}'', ``\textit{accountability}'',  ``\textit{transparency}'', and ``\textit{safety}'' are quite prevalent across these papers.
In contrast, values that align with more critical framing~\cite{mitra2026towards}---such as ``\textit{emancipation}'', ``\textit{democracy}'', and ``\textit{participation}''---are mentioned rarely.
Other frequently mentioned values include system values (\eg, ``\textit{accuracy}'' and ``\textit{efficiency}'') and research values (\eg, ``\textit{reproducibility}'') that have traditionally been considered important in IR research.
We also find mentions of values relevant to technology deployment and adoption, such as ``\textit{practicality}'' and ``\textit{cloud dependency}''.
Interestingly, while Birhane et al.~\cite{birhane2022values} found ``\textit{novelty}'' (\wrt a new algorithm or approach) as a frequently mentioned value in ML research, we find that IR-for-Good authors focus relatively more on studying existing frameworks and are less likely to emphasize novelty even when proposing new approaches. One paper explicitly notes that the goal is not to introduce novel architectures but minimize cost and cloud dependence. 
We welcome this departure from overemphasis on novelty in research, which might make space for more critical reflection on prior work.
Furthermore, comparing our findings with Birhane et al.~\cite{birhane2022values}, we find a higher focus on user-centric values such as ``\textit{user empowerment}'' and ``\textit{accessibility}'' which may be a product of IR's existing focus of user-centered research.

Considering the track's explicit emphasis of systemic risks and social progress in the call for papers, we note an underrepresentation of desirable societal outcomes relevant to the track's ``Specific areas of interest'' (\eg, informed citizenry, democracy, emancipation, anti-oppression, and social justice).
While some of these societally-focused values appear in the corpus, they are sometimes used inappropriately (\eg, see the discussion on ``\textit{democracy}'' in Section~\ref{sec:analysis-politic}).

\label{sec:analysis-value}

\subsection{Technocentrism}
\label{sec:analysis-technocentrism}
One of the dominant patterns we observe in the corpus of papers we analyzed is technocentric thinking.
Technocentrism is defined as ``\textit{the tendency to view technology as a central component for addressing complex social issues and driving transformative changes}''~\cite{ross2023technocentrism}; or as Papert~\cite{papert1988critique} put it: ``\textit{Technocentrism is the fallacy of referring all questions to the technology}''.
IR is a technology-focused discipline.
So, it warrants a discussion upfront on what alternatives to technocentrism in IR look like to clarify the object of our critique.
A relevant example can be found within IR: The CHIIR\footnote{https://chiir.org/} community that focuses on user-centered IR research.
CHIIR being user-centered does not minimize the community's focus on technological aspects, but rather additionally emphasizes that relevant scientific inquiry be situated in the context of how people interact with information and consequently the need for drawing from relevant scholarship from disciplines like sociology, ethnography, psychology, and HCI.
Likewise, our critique of technocentrism is about inadequate grounding in real-world sociopolitical struggles and engagement with critical scholarship from STS, CT, FAccT\footnote{https://facctconference.org/}, and HCI.

In the context of our analysis of IR-for-Good papers, we find that technocentrism manifests in following forms:
\begin{enumerate*}[label=(\roman*)]
    \item Aggrandizing claims about the centrality of technology's role in society and our lives,
    \item insufficient engagement with the complexity of the sociopolitical context in which the technology is situated, and
    \item overclaiming the potential of technical fixes in mitigating societal risks.
\end{enumerate*}

\para{Claims about technology's centrality in society}
In almost every paper in our corpus, we find claims of technology's remarkable advancements, increasing proliferation and ubiquity, performance of critical social functions, transformative impact, or promising future potential.
These claims are sometimes presented with supporting references and at other times as self-evident---but always serve as an \textit{ode to technology} reemphasizing technology's importance as an unassailable fact.
We find at least one such occurrence in 17 of the 19 papers in our corpus.
Besides these assertions often being subjective, it is useful to reflect on their intended purpose and potential externalities.
These statements most commonly appear in the paper abstract and introduction section.
Authors often make these statements to reinforce the importance of the technology in whose context they conduct their work---in turn to justify their own research.
This reflects a common style of writing papers in the field further replicated by other authors probably to blend in.
But these statements also reveal the prevalence of technological optimism and technocentric thinking within the IR community, and the practice of including them further perpetuates technocentrism as a community norm.

It is not just the inclusion of these claims but oftentimes the absence of critical reflection on the implications of them being true that is revealing.
Widespread adoption of technology in itself does not constitute a positive societal outcome, and if certain technologies do serve critical social functions or realize social transformations, then we must interrogate who benefits from---and who pays the cost for---it being so~\cite{franklin1999real}. Who gets to shape and wield this technology and does the transformation caused by the technology concentrate or redistribute power?
Ultimately, do these pronouncements reinforce belief in \textit{technological determinism}\footnote{Technological determinism is a reductionist theory that technology progresses following its own internal logic of efficiency while shaping society and culture.} and erase the choice to  collectively refuse the technology in question~\cite{barocas2020not} and reimagine alternative sociotechnical futures~\cite{mitra2025search} for ourselves?

\para{Engagement with sociopolitical complexities}
We observe that some authors operationalize abstract formalizations that act as strawman of underlying societal concerns.
By restricting their inquiry wholly to abstract formulations, authors seem to side-step engaging with the complexity of the sociopolitical context and power relations in which their work is situated.
Often, these fundamental complexities are acknowledged but the responsibility to address them are pushed downstream as operational concerns.
For example, some authors acknowledge that their fairness formulations do not adequately consider the multidimensional, nondiscrete, relational, intersectional, and socially-constructed nature of demographic attributes nor the risks to marginalized communities from the collection of such data, which is an important critique~\cite{pinney2023much,hanna2020towards} of the broader fairness literature. 
But nonetheless, after acknowledging these concerns, some authors continue to work within the problematic frames further reinforcing them.
Other authors assume the existence of responsible governance and accountability frameworks including human oversight without adequate discussion of their feasibility and consideration of the risk that human actors overseeing these systems may end up not being afforded real power and put in a position to simply serve as the moral crumple zone~\cite{elish2019moral} of automated systems.
Inadequate engagement with the social sciences also raises concerns of epistemic and conceptual rigor~\cite{olteanu2025rigor}.
For example, one of the papers acknowledges that intersectionality should not be reduced to achieving fairness towards all intersectional groups but then proceeds to do the same.
In one paper, authors employ an evaluation dataset where intersectional bias is simulated using the cumulative additive model which has been critiqued~\cite{bowleg2016invited,hancock2007multiplication} for contradicting intersectionality's core premise that multiple identities jointly produce biased outcomes.
On topics like fairness, IR needs more deliberate engagement with existing sociotechnical critique, \eg,~\cite{jacobs2021measurement,selbst2019fairness}, and develop adequate theories of change of how the research relates to concerns of structural injustices in society.

\para{Claims about technical fixes}
We find that authors who propose algorithmic interventions typically report evaluation results on datasets without substantial qualitative analysis of how the intervention changes the system outputs or adequate consideration for consequential validity~\cite{jacobs2021measurement}---\ie, whether improving specified metrics on specified datasets necessarily lead to materially addressing societal concerns.
Yet, in several of these papers the authors make overtly strong claims without adequate support about the social impact of their work, such as contributing to civic safety, supporting journalists and researchers, assisting clinicians in evidence-based care, democratizing access to knowledge, working towards
emancipatory knowledge infrastructures, and improving real-world outcomes for marginalized groups.
The combination of primarily focusing on technical fixes, lack of real-world validation, and the overclaiming of potential impact risk perpetuating technosolutionism~\cite{nyabola2023defining} within the field.

\subsection{Political values and normative stances}
\label{sec:analysis-politic}
In our analysis, we find support for recent claims~\cite{mitra2026jedi,mitra2026towards} about the depolitization of societally-motivated IR research.
We find that papers accepted at ECIR 2026 IR-for-Good Track typically avoid explicit political framing, and instead discuss issues through technocentric frames like bias, fairness, diversity, transparency, safety, and responsibility.
Of the rare few explicit usages of political terminologies, the concept of democracy appears in four of the 19 papers.
In one of the papers it is in the context of ``democratic discourse'' and in another it relates to one of the information needs studied in that work.
The remaining two papers use the word ``democratize'' divorced from its political meaning to signify making technology or information artifacts more widely available.

Two papers from our corpus stand out in their direct engagement with political topics.
One of these papers studies political stances of large language models (LLMs) on politically sensitive topics.
While the authors motivate their work within a frame of political bias, they do not commit to any normative basis by which to determine what LLM output is more socially appropriate.
Similar lack of normative stance with respect to political bias have been critiqued~\cite{mitra2025search,mitra2026towards} for making way for ``algorithmic bothsidesism''.
The other paper analyzes a popular IR benchmark with respect to representation of different narrative frames about immigration.
The paper adopts an explicit political lens for analysis with a topic-appropriate justice-oriented normative stance.
It identifies data systems as source of knowledge and power before problematizing how IR benchmarks reproduce oppressive political hierarchization.
The paper draws connections with epistemic injustice and data colonialism; and engages with critical perspectives from sociology, philosophy, and Marxist and feminist scholars.

Overall, our analysis indicate that explicit political engagement remains an exception, rather than a rule, in IR-for-Good research.
Work on bias, fairness, and transparency are not meaningfully situated in the context of gender and racial justice nor decolonial and class struggles.
Reflections on how asymmetric power relations between dominant and oppressed groups and between multinational corporations, state actors, and civil society impact our pursuit of societal good is absent in these papers.
When social responsibility and accountability are discussed they are typically presented as disembodied concerns, referred to the technological systems instead of to those who hold power over these systems.

\subsection{Whose voices are represented?}
\label{sec:analysis-who}

In ``situated knowledges''~\cite{haraway2013situated}, Haraway argues against the idea of objectivity, stating that all knowledge is  situated in geographical and historical context as well as positionality (the social dimension).
To understand from whose perspective IR-for-Good research is being conducted, we consider the institutional affiliations and disciplines of authors. 
We focus on information that is available in the conference proceedings, which we extend by extracting ``Areas of interest'' tags from the authors' Google Scholar profiles as a representation of the field of research that authors self-identify with.
10 of the 69 authors do not have a Google Scholar profile and five of the authors that do have a profile do not have field tags.
We work with data from the remainder of the authors after confirming that every paper has at least one author with tags.
To ensure papers with many authors are not given more weight in this analysis, we normalize counts of geographic locations and field tags by the number of authors on the paper.
\Eg,
\[
\text{count}_{\text{tag}}= \sum_{\text{paper}}{ \sum_{\text{author}} \frac{\mathbbm{1}(\text{author has tag})}{\# \text{authors on paper}}}
\]

Considering this weighted count, we find that Europe is the most prominent geographic region of author institution (65\%), with contributions from eight different European countries and the Netherlands as the most prominent country (21\%).
This reflects the fact that ECIR is a European conference that was held in the Netherlands in 2026.
North America contributes with 18\%, split between 9\% Canadian institutes and 8\% affiliated with institutes from the USA. Furthermore, 7\% of authors are located in South Asia (India, Bangladesh), 5\% in West Asia (Qatar) and 4\% in Southeast Asia (Vietnam). 
Most authors come from well-funded Western institutions, with a noticeable lack of authors from African and Latin American institutions.
Given that 85\% of the world's population live in the Global South~\cite{veron2023much}, IR cannot meaningfully aim for societal good without representative participation of Global South scholars.
Publications from the Global South have also been shown to more strongly align with priorities of local communities~\cite{Kassouf13082026}.
So, we recommend that the IR-for-Good Track, in spite of ECIR's Europe-focus, take steps to increase global participation.

\begin{figure}[t]
    \centering
    \includegraphics[width=0.8\linewidth]{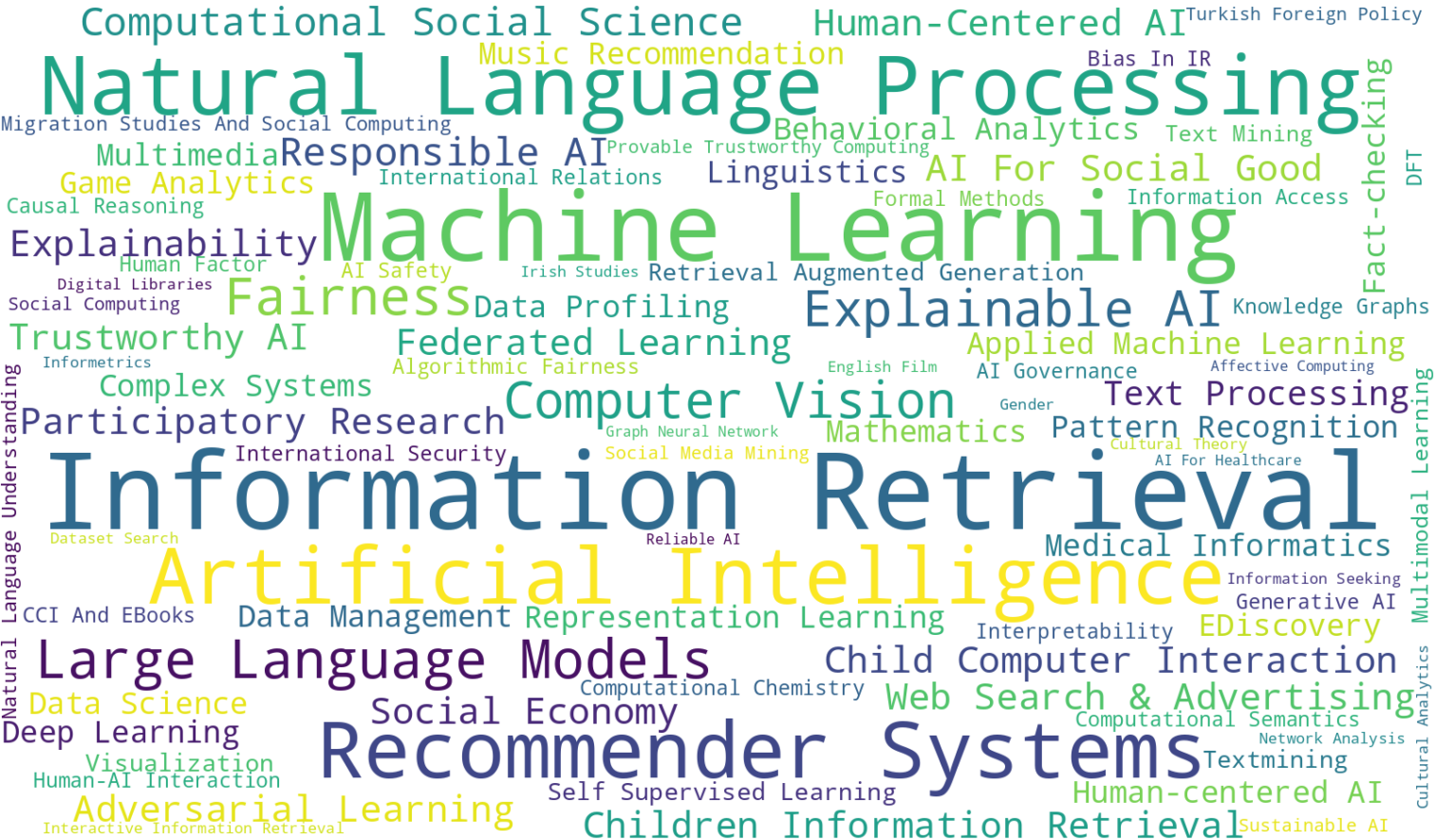}
    \caption{Word cloud of field tags from Google Scholar profiles of authors, weighted by the inverse of the number of co-authors.}
    \label{fig:Wordcloud_research_tags}
\end{figure}

An overview of author's field tags can be found in Figure~\ref{fig:Wordcloud_research_tags}.
A majority of the tags refer to computer science fields, with most frequent occurrences of ``Information Retrieval'', ``Machine Learning'', Artificial Intelligence'', ``Recommender Systems'', and ``Natural Language Processing''.
Also represented are topics relevant to FACTS, such as ``Fairness'', ``Explainability'', and ``Responsible AI'' as well as Human-Centred disciplines like ``Human-Centered AI'' and ``Child Computer Interaction''.
Only few research tags correspond to the social sciences, \eg, ``Social Science'', ``Participatory research'', and ``Migration Studies and Social Computing''.
Upon closer inspection only 6 of the 19 papers have at least one co-author with at least one social science related field tag.
The IR-for-Good Track should aim to boost cross-disciplinary participation so that its work is better informed by sociotechnical analyses of underlying concerns~\cite{zangerle2025beyond,mitra2026towards}.

\subsection{Tensions and trade-offs}
\label{sec:analysis-tension}
The IR-for-Good papers that we analyze often explicitly mention tensions and trade-offs between different desirable outcomes.
For example we find mentions of latency-storage-compute trade-offs as well as the need to balance different dimensions of fairness (\eg, user \vs item fairness and racial \vs gender fairness).
But the most common pattern we observe is to frame equity, fairness, interpretability, and long-term societally-beneficial outcomes in friction with model utility and engagement.
Likewise, one of the papers call out how the promotion of human values is challenged by the economic pressure for speed and automation.
But maybe these tensions are better understood not as conflicts between different outcomes but between the interests of different stakeholders~\cite{mitra2025search,mitra2024sociotechnical}.
We should critically interrogate who stands to benefit from speed, automation, and engagement, and who benefits from the promotion of humanistic principles and equity.
As Canadian physicist and activist Ursula Franklin~\cite{franklin1999real} put it:
\begin{quoting}
    ``\textit{Whenever someone talks to you about the benefits and costs of a particular project, don’t ask `What benefits?' ask `Whose benefits and whose costs?'}''
\end{quoting}
These tensions may also be at least partially products of the prevalent positivist views of the role of IR systems and the baked-in logics of consumption~\cite{mitra2026towards}.
For example, if we reframe the goal of IR systems to serve as tools in collective sense-making and the social construction of knowledge then equity and fairness become a prerequisite to utility, not a conflicting demand.

\section{Theory of Change}
\label{sec:toc}
For IR research to affect societal good, the community needs to theorize what constitutes ``good''~\cite{belkin1976some}.
 The process of theorization is fundamentally a negotiation between competing normative values, political ideologies, sociotechnical imaginaries, worldviews, and theories of change within the community.
 This negotiation is both important and urgent in light of the increasing concentration of global power in the hands of private technology corporations~\cite{oremus2017big,whittaker2021steep,KakWest2023,wef2024world,birhane2026big} and the rising tide of tech-authoritarian movements~\cite{gebru2023eugenics,duran2026nerd}, and the growing techlash and public resistance\footnote{\url{https://airesistlist.org/}}\textsuperscript{,}\footnote{\url{https://www.technologyreview.com/2026/03/02/1133814/i-checked-out-londons-biggest-ever-anti-ai-protest/}}\textsuperscript{,}\footnote{\url{https://www.cnbc.com/2026/08/29/tech-backlash-ai-data-centers-elections.html}}\textsuperscript{,}\footnote{\url{https://montrealgazette.com/news/photos-anti-ai-protest-in-montreal/}}\textsuperscript{,}\footnote{\url{https://www.theguardian.com/us-news/2026/sep/24/climate-protesters-ai}}\textsuperscript{,}\footnote{\url{https://www.npr.org/2026/09/21/nx-s1-5927288/data-center-election-voters-ai}} in its wake.

We situate our work in the context of the growing number of calls within the IR community to make explicit our values, that we discussed in Section~\ref{sec:related}.
By analyzing the values represented in the ECIR 2026 IR-for-Good Track, we want to encourage the community to critically reflect on and deliberately shape what impact we want our discipline to have on society and what sociotechnical futures we are collectively endeavouring to realize as a research community.
Societally-motivated IR research is saliently political, and our work aims to challenge the depoliticization of our scholarship.
We hope that our findings will raise awareness of the dominance of technocentric thinking and technosolutionist mindset within the community and encourage us to practice more reflexivity in our work.
Ultimately, this work is intended as an explicit call-to-action to the IR community to engage in shared struggle to ensure that online information access supports the pursuit for social justice, emancipation, and democracy.

\para{Limitations}
This work is an initial attempt to understand what the IR-for-Good community values and relevant community norms.
Our conclusions are based on a small snapshot of work that has been done in the field around a particular point in time that may have been influenced by specific circumstances of the conference, such as where it was hosted and ongoing technological and sociopolitical developments in the world around that time.
Readers are therefore cautioned to carefully interpret these findings.

Our analysis is also limited in its scope in that we only study papers that were accepted to the track.
Our analysis may not reflect the broader range of work happening in this area, especially work on emerging topics or those employing more cross-disciplinary or politicized lenses that may have been rejected during the reviewing process because of the community's current dominant values.

Our analysis is also constrained only to the study of published papers which may serve as no more than a crude representation of the community's actual values.
It also ignores other activities that were part of the track program, including Madeleine Daepp's keynote based on her fieldwork in Taiwan and India during the 2024 mega-elections and Djoerd Hiemstra's invited talk on open shared infrastructure for online information access.
The track paper presentations also involved one presenting author calling out the ongoing genocide of Palestinians in Gaza.
While these are out of scope of our analysis, they reflect critical political thoughts and actions of the members of our community.

\para{Potential negative externalities}
In presenting our analysis, we have intentionally tried to obfuscate as best as possible the identity of papers with respect to specific critique.
We hope our analysis will be seen by the community as an invitation to engage in critical discourse about our shared values, and not discourage researchers from engaging in this critical research out of apprehension of future critique.
We also hope researchers engage with the substance of our critique and not superficially adapt their writing styles in response.
For example, by naming the prevalent practice of including odes to technology we do not just want to influence how the community motivates its current work in writing but to invite the community to critically reflect on whether it should be conducting different research.
Likewise, we want our community to substantially engage with other disciplines, not superficially cite critical literature.
Lastly, we may risk bad-faith critique about the politicization of research.
As a community we should both anticipate such push back and be prepared to defend aligning our work with the struggles for justice, liberation, and democracy.

\section{Conclusion}
\label{sec:conclusion}
We have analyzed the ECIR 2026 IR-for-Good Track papers demonstrating---with an intent to challenge---the prevalence of technocentrism in the field and the depoliticization of societally-motivated IR research.
Going forward, we invite the community to routinely engage in critical reflection on  how we conduct our research and the sociopolitical implications of our work.
We should remain mindful that what is valued is relational; what we value as a research community does not only shape our work but also how our work is valued by others in existing sociopolitical context.
The collective choices we make at this juncture of time will ripple through our futures, both the technological and the sociopolitical.
So, let us make that decision intentionally, collectively, and boldly.

\begin{credits}
\subsubsection{\ackname}
We express our sincere gratitude to Sireesh Gururaja for the browser extension Tractor Beam that was invaluable for our manual data annotation.
\end{credits}

\bibliographystyle{splncs04}
\bibliography{bibtex}

@STRING{sigir = {Proc. SIGIR}}

@STRING{ecir = {Proc. ECIR}}

@STRING{neurips = {Proc. NeurIPS}}

@STRING{facct = {Proc. FAccT}}

@STRING{recsys = {Proc. RecSys}}

@String{Computer = "{IEEE} Computer" }

@String{Springer = "Springer-Verlag" }

@inproceedings{belkin1976some,
  title={Some ethical and political implications of theoretical research in information science},
  author={Belkin, NJ and Robertson, SE},
  booktitle={Proceedings of the ASIS Annual Meeting},
  year={1976}
}

@inproceedings{jacobs2021measurement,
  title={Measurement and fairness},
  author={Jacobs, Abigail Z and Wallach, Hanna},
  booktitle={Proceedings of the 2021 ACM conference on fairness, accountability, and transparency},
  pages={375--385},
  year={2021}
}

@inproceedings{birhane2022values,
  title={The values encoded in machine learning research},
  author={Birhane, Abeba and Kalluri, Pratyusha and Card, Dallas and Agnew, William and Dotan, Ravit and Bao, Michelle},
  booktitle={2022 ACM Conference on Fairness, Accountability, and Transparency},
  pages={173--184},
  year={2022}
}

@article{whittaker2021steep,
  title={The steep cost of capture},
  author={Whittaker, Meredith},
  journal={Interactions},
  volume={28},
  number={6},
  pages={50--55},
  year={2021},
  publisher={ACM New York, NY, USA}
}

@article{oremus2017big,
  author = "Oremus, Will",
  title = "Big Tobacco. Big Pharma. Big Tech?",
  url = "https://slate.com/technology/2017/11/how-silicon-valley-became-big-tech.html",
  year = "2017"
}

@inproceedings{culpepper2018research,
  title={Research frontiers in information retrieval: Report from the third strategic workshop on information retrieval in lorne (swirl 2018)},
  author={Culpepper, J Shane and Diaz, Fernando and Smucker, Mark D},
  booktitle={ACM SIGIR Forum},
  volume={52},
  number={1},
  pages={34--90},
  year={2018},
  organization={ACM New York, NY, USA}
}

@inproceedings{olteanu2021facts,
  title={FACTS-IR: fairness, accountability, confidentiality, transparency, and safety in information retrieval},
  author={Olteanu, Alexandra and Garcia-Gathright, Jean and de Rijke, Maarten and Ekstrand, Michael D and Roegiest, Adam and Lipani, Aldo and Beutel, Alex and Olteanu, Alexandra and Lucic, Ana and Stoica, Ana-Andreea and others},
  booktitle={ACM SIGIR Forum},
  volume={53},
  number={2},
  pages={20--43},
  year={2021},
  organization={ACM New York, NY, USA}
}

@inproceedings{barocas2020not,
  title={When not to design, build, or deploy},
  author={Barocas, Solon and Biega, Asia J and Fish, Benjamin and Niklas, J{\k{e}}drzej and Stark, Luke},
  booktitle={Proceedings of the 2020 Conference on Fairness, Accountability, and Transparency},
  pages={695--695},
  year={2020}
}

@incollection{noble2018algorithms,
  title={Algorithms of oppression},
  author={Noble, Safiya Umoja},
  booktitle={Algorithms of oppression},
  year={2018},
  publisher={New York university press}
}

@inproceedings{pinney2023much,
  title={Much Ado About Gender: Current Practices and Future Recommendations for Appropriate Gender-Aware Information Access},
  author={Pinney, Christine and Raj, Amifa and Hanna, Alex and Ekstrand, Michael D},
  booktitle={Proceedings of the 2023 Conference on Human Information Interaction and Retrieval},
  pages={269--279},
  year={2023}
}

@article{auger2013speculative,
  title={Speculative design: crafting the speculation},
  author={Auger, James},
  journal={Digital Creativity},
  volume={24},
  number={1},
  pages={11--35},
  year={2013},
  publisher={Taylor \& Francis}
}

@article{gebru2023eugenics,
  title={Eugenics and The Promise of Utopia through Artificial General Intelligence},
  author={Gebru, Timnit and Torres, {\'E}mile P},
  journal={First Monday},
  year={2023}
}

@article{mitra2025search,
  title={Search and Society: Reimagining Information Access for Radical Futures},
  author={Mitra, Bhaskar},
  journal={Information Retrieval Research},
  volume={1},
  number={1},
  pages={47--92},
  year={2025}
}

@misc{wef2024world,
  title={World Economic Forum Global Risks Report 2024},
  author={World Economic Forum},
  url={https://www.weforum.org/publications/global-risks-report-2024/},
  year={2024}
}

@misc{KakWest2023,
  author = {Amba Kak and Sarah Myers West},
  title = {AI Now 2023 Landscape: Confronting Tech Power},
  year = {2023},
  url = {https://ainowinstitute.org/2023-landscape},
  note = {AI Now Institute}
}

@incollection{mitra2024sociotechnical,
  title={Sociotechnical Implications of Generative Artificial Intelligence for Information Access},
  author={Mitra, Bhaskar and Cramer, Henriette and Gurevich, Olya},
  booktitle={Information Access in the Era of Generative AI},
  pages={161--200},
  year={2024},
  publisher={Springer}
}

@article{mitra2025emancipatory,
  title={Emancipatory Information Retrieval},
  author={Mitra, Bhaskar},
  journal={Information Retrieval Research},
  volume={1},
  number={2},
  pages={313--339},
  year={2025}
}

@article{noble2025president,
  title={President Trump’s War on “Woke AI” Is a Civil Liberties Nightmare},
  author={Noble, Tori and Walsh, Kit},
  journal={Electronic Frontier Foundation Deeplinks Blog},
  year={2025}
}

@article{lu2025we,
  title={We tried out DeepSeek. It worked well, until we asked it about Tiananmen Square and Taiwan},
  author={Lu, Donna},
  journal={The Guardian},
  year={2025}
}

@article{kerr2025musk,
  title={Musk’s AI Grok bot rants about ‘white genocide’ in South Africa in unrelated chats},
  author={Kerr, Dara},
  journal={The Guardian},
  year={2025}
}

@article{taylor2025musk,
  title={Musk’s AI firm forced to delete posts praising Hitler from Grok chatbot},
  author={Taylor, Josh},
  journal={The Guardian},
  year={2025}
}

@inproceedings{trippas2025report,
  title={Report from the fourth strategic workshop on information retrieval in lorne (swirl 2025)},
  author={Trippas, Johanne R and Culpepper, J Shane and others},
  booktitle={ACM SIGIR Forum},
  volume={59},
  number={1},
  pages={68},
  year={2025}
}

@inproceedings{vrijenhoek2023report,
  title={Report on normalize: The first workshop on the normative design and evaluation of recommender systems},
  author={Vrijenhoek, Sanne and Michiels, Lien and Kruse, Johannes and Starke, Alain and Guerrero, Jordi Viader and Tintarev, Nava},
  booktitle={CEUR Workshop Proceedings},
  volume={3639},
  year={2023},
  organization={CEUR-WS}
}

@article{veron2023much,
  title={Much of the Global South is on Ukraine's Side},
  author={Ver{\'o}n, Nicolas},
  journal={Peterson Institute for International Economics},
  year={2023}
}

@inproceedings{werthner2020vienna,
  title={The Vienna manifesto on digital humanism},
  author={Werthner, Hannes},
  booktitle={Digital transformation and ethics},
  pages={338--357},
  year={2020},
  organization={Ecowin}
}

@article{friedman1996value,
  title={Value-sensitive design},
  author={Friedman, Batya},
  journal={interactions},
  volume={3},
  number={6},
  pages={16--23},
  year={1996},
  publisher={ACM New York, NY, USA}
}

@misc{mitra2025ir,
  title={What is IR-for-Good?},
  author={Mitra, Bhaskar and Heuss, Maria},
  year={2025},
  howpublished={\url{https://bhaskar-mitra.github.io/posts/2025/09/01/what-is-ir-for-good/}}
}

@inproceedings{mitra2026jedi,
  title={Justice, Emancipation, Democracy, and Information Access (JEDI): The SIGIR Workshop on Resisting Corporate and Authoritarian Capture of Information Access Platforms},
  author={Mitra, Bhaskar and Mckay, Dana and Ekstrand, Michael D. and Vrijenhoek, Sanne and Murray, Maria},
  booktitle={sigir},
  year={2026}
}

@inproceedings{hanna2020towards,
  title={Towards a critical race methodology in algorithmic fairness},
  author={Hanna, Alex and Denton, Remi and Smart, Andrew and Smith-Loud, Jamila},
  booktitle={Proceedings of the 2020 conference on fairness, accountability, and transparency},
  pages={501--512},
  year={2020}
}

@inproceedings{zangerle2025beyond,
  title={Beyond Algorithms: Reclaiming the Interdisciplinary Roots of Recommender Systems (BEYOND 2025)},
  author={Zangerle, Eva and Said, Alan and Bauer, Christine},
  booktitle=recsys,
  pages={1360--1361},
  year={2025}
}

@inproceedings{olteanu2025rigor,
  title={Rigor in AI: Doing rigorous AI work requires a broader, responsible AI-informed conception of rigor},
  author={Olteanu, Alexandra and Blodgett, Su Lin and Balayn, Agathe and Wang, Angelina and Diaz, Fernando and Calmon, Flavio and Mitchell, Margaret and Ekstrand, Michael and Binns, Reuben and Barocas, Solon},
  booktitle={neurips},
  year={2025}
}

@article{epstein2015search,
  title={The search engine manipulation effect (SEME) and its possible impact on the outcomes of elections},
  author={Epstein, Robert and Robertson, Ronald E},
  journal={Proceedings of the national academy of sciences},
  volume={112},
  number={33},
  pages={E4512--E4521},
  year={2015},
  publisher={National Academy of Sciences}
}

@article{mitra2026towards,
  title={Towards Critical IR Theories and Practices},
  author={Mitra, Bhaskar},
  journal={ACM Sigir forum},
  volume={60},
  number={1},
  year={2026},
  organization={ACM}
}

@article{introna2000shaping,
  title={Shaping the Web: Why the politics of search engines matters},
  author={Introna, Lucas D and Nissenbaum, Helen},
  journal={The information society},
  volume={16},
  number={3},
  pages={169--185},
  year={2000},
  publisher={Taylor \& Francis}
}

@book{graham2023investigating,
  title={Investigating Google’s search engine: Ethics, algorithms, and the machines built to read us},
  author={Graham, Rosie},
  year={2023},
  publisher={Bloomsbury Publishing}
}

@inproceedings{anand2026report,
  title={Report on the 48th European Conference on Information Retrieval (ECIR 2026)},
  author={Anand, Avishek and Urbano, Juli{\'a}n and Ren, Zhaochun and Verberne, Suzan and Heuss, Maria and Mitra, Bhaskar and Fr{\"o}be, Maik and Merker, Jan Heinrich and Scells, Harrisen},
  booktitle={ACM SIGIR Forum},
  volume={60},
  number={1},
  pages={1--18},
  year={2026},
  organization={ACM New York, NY, USA}
}

@incollection{haraway2013situated,
  title={Situated knowledges: The science question in feminism and the privilege of partial perspective},
  author={Haraway, Donna},
  booktitle={Women, science, and technology},
  pages={455--472},
  year={2013},
  publisher={Routledge}
}

@incollection{winner2017artifacts,
  title={Do artifacts have politics?},
  author={Winner, Langdon},
  booktitle={Daedalus},
  pages={121-136},
  volume={109},
  year={1980},
  publisher={The MIT Press}
}

@article{rogaway2015moral,
  title={The moral character of cryptographic work},
  author={Rogaway, Phillip},
  journal={Cryptology ePrint Archive},
  year={2015}
}

@article{nissenbaum2001computer,
  title={How computer systems embody values},
  author={Nissenbaum, Helen},
  journal={Computer},
  volume={34},
  number={3},
  pages={120--119},
  year={2001},
  publisher={IEEE}
}

@incollection{ross2023technocentrism,
  title={Technocentrism},
  author={Ross, Jen and Alsayegh, Nada},
  booktitle={EdTechnica: The Open Encyclopedia of Educational Technology},
  pages={251--254},
  year={2023},
  publisher={EdTech Books}
}

@incollection{papert1988critique,
  title={A critique of technocentrism in thinking about the school of the future},
  author={Papert, Seymour},
  booktitle={Children in the information age},
  pages={3--18},
  year={1988},
  publisher={Elsevier}
}

@book{franklin1999real,
  title={The real world of technology},
  author={Franklin, Ursula M},
  year={1999},
  publisher={House of Anansi}
}

@article{elish2019moral,
  title={Moral crumple zones: Cautionary tales in human-robot interaction},
  author={Elish, Madeleine Clare},
  journal={Engaging Science, Technology, and Society (pre-print)},
  year={2019}
}

@article{bowleg2016invited,
  title={Invited reflection: Quantifying intersectionality},
  author={Bowleg, Lisa and Bauer, Greta},
  journal={Psychology of Women Quarterly},
  volume={40},
  number={3},
  pages={337--341},
  year={2016},
  publisher={Sage Publications Sage CA: Los Angeles, CA}
}

@article{hancock2007multiplication,
  title={When multiplication doesn't equal quick addition: Examining intersectionality as a research paradigm},
  author={Hancock, Ange-Marie},
  journal={Perspectives on politics},
  volume={5},
  number={1},
  pages={63--79},
  year={2007},
  publisher={Cambridge University Press}
}

@techreport{nyabola2023defining,
 URL = {http://www.jstor.org/stable/resrep49208.4},
 author = {Nyabola, Nanjala},
 institution = {Atlantic Council},
 pages = {2--3},
 title = {Digital Identities and Border Cultures: The Limits of Technosolutionism in the Management of Human Mobility},
 year = {2023}
}

@article{Kassouf13082026,
author = {Ana Lucia Kassouf and Lucas Ronconi},
title = {Topical disconnect between research and needs: the importance of author location},
journal = {Third World Quarterly},
volume = {0},
number = {0},
pages = {1--16},
year = {2026},
publisher = {Routledge},
}

@book{duran2026nerd,
  title={The Nerd Reich: Silicon Valley fascism and the war on democracy},
  author={Dur{\'a}n, Gil},
  year={2026},
  publisher={Simon and Schuster}
}

@inproceedings{birhane2026big,
  title={Big AI's Regulatory Capture: Mapping Industry Interference and Government Complicity},
  author={Birhane, Abeba and Angius, Riccardo and Agnew, William and Pandit, Harshvardhan J and Mitra, Bhaskar and Dobbe, Roel and Talat, Zeerak},
  booktitle={facct},
  pages={2586--2607},
  year={2026}
}

@article{graham2023ethical,
  title={The ethical dimensions of Google autocomplete},
  author={Graham, Rosie},
  journal={Big Data \& Society},
  volume={10},
  number={1},
  pages={20539517231156518},
  year={2023},
  publisher={SAGE Publications Sage UK: London, England}
}

@article{urman2022auditing,
  title={Auditing the representation of migrants in image web search results},
  author={Urman, Aleksandra and Makhortykh, Mykola and Ulloa, Roberto},
  journal={Humanities and Social Sciences Communications},
  volume={9},
  number={1},
  pages={130},
  year={2022},
  publisher={Palgrave}
}

@article{thompson2022fed,
  title={Fed up with Google, conspiracy theorists turn to DuckDuckGo},
  author={Thompson, Stuart A},
  journal={The New York Times},
  volume={28},
  year={2022}
}

@article{sundin2026undesirable,
  title={Undesirable Results: The US Right Wing's Perception of the Politics of Search Engines},
  author={Sundin, Olof},
  journal={Information \& Culture},
  volume={61},
  number={2},
  pages={145--166},
  year={2026},
  publisher={University of Texas Press}
}

@inproceedings{selbst2019fairness,
  title={Fairness and abstraction in sociotechnical systems},
  author={Selbst, Andrew D and Boyd, Danah and Friedler, Sorelle A and Venkatasubramanian, Suresh and Vertesi, Janet},
  booktitle={Proceedings of the conference on fairness, accountability, and transparency},
  pages={59--68},
  year={2019}
}
\end{document}